\pdfoutput=1
\documentclass[11pt,a4paper]{article}

\usepackage[margin=1in]{geometry}
\usepackage{amsmath,amssymb,mathtools}
\usepackage{microtype}
\usepackage{booktabs,array,longtable,multirow}
\usepackage{graphicx}
\usepackage{placeins}
\usepackage{authblk}

\usepackage{xcolor}
\usepackage[colorlinks=true,linkcolor=blue!60!black,citecolor=blue!60!black,urlcolor=blue!60!black]{hyperref}
\hypersetup{
  hypertexnames=false,
  pdftitle={Encoding Dependent Weak Field Selection in Reversible Cellular Automata},
  pdfauthor={Serkan Sirt, Gerhard G. Fischer, Mustafa Arikan},
  pdfsubject={Reversible cellular automata, brickwork dynamics, parent Hamiltonians, and weak-field selection},
  pdfkeywords={Reversible cellular automata, Brickwork dynamics, Parent Hamiltonians, Spacetime histories, Degenerate perturbation theory, Weak-field selection}
}

\newcommand{\Fix}{\operatorname{Fix}}
\newcommand{\distH}{d_{\rm H}}

\newcommand{\vac}{\emptyset}
\newcommand{\Umix}{U_{\rm mix}}
\newcommand{\Ustr}{U_{\rm str}}
\newcommand{\Ucs}{U_{\rm cs}}
\newcommand{\Uhc}{U_{\rm hc}}

\title{Encoding Dependent Weak Field Selection in Reversible Cellular Automata}

\author[1]{Serkan Sirt$^\star$\thanks{Corresponding author: \href{mailto:serkansirt@gmail.com}{\texttt{serkansirt@gmail.com}}}}
\author[2]{Gerhard G. Fischer}
\author[2]{Mustafa Arikan$^\dagger$\thanks{Corresponding author: \href{mailto:arikan@ihp-microelectronics.com}{\texttt{arikan@ihp-microelectronics.com}}}}

\affil[1]{Paul-Drude-Institut f\"ur Festk\"orperelektronik, Leibniz-Institut im Forschungsverbund Berlin e.V., Hausvogteiplatz 5--7, 10117 Berlin, Germany}
\affil[2]{IHP -- Leibniz Institute for High Performance Microelectronics, Im Technologiepark 25, 15236 Frankfurt (Oder), Germany}

\date{}

\begin{document}

\maketitle

\begin{abstract}
Parent Hamiltonians can be constructed to assign zero energy to spacetime diagrams that follow a deterministic update rule and a finite energy penalty to those that violate the rule. By comparing half- and full-step parent encodings of the same reversible brickwork dynamics, we show that the relative energy changes caused by a weak transverse field are determined not only by the full-time histories of a reversible cellular automaton but also by the choice of parent Hamiltonian. For an alphabet with three states $(\varnothing,-,+)$, we use the hardcore vacancy swap and charge swap rules as two case studies. In the half-step brickwork parent, the energy penalty for a defect at any one site is $2J$, independent of the local state and the reversible rule. For the uniform transverse field used here, the diagonal shift at second order is the same for all valid histories. Depending on the local state and the update rule, however, the energy penalty for the same type of defect in the full-step parent is either $2J$ or $3J$. Therefore, the perturbation can discriminate between the histories. When vacancies are absent, the hardcore vacancy swap rule favors independent pairs with equal charges, while the charge swap rule favors pairs with opposite charges on the even bricks. In the latter case, a finite vacancy penalty shows that the effective interaction comes from virtual vacancy states and disappears when these states are strongly suppressed.
\end{abstract}


\tableofcontents
\clearpage
\section{Introduction}
\label{sec:intro}
Cellular automata (CA) are discrete dynamical systems where simple local update rules can produce complex behavior over large scales of space and time~\cite{Wolfram1983CAStatMech,Fuks2023}. Despite the simplicity of the local rules and the resulting complex global behavior, the microscopic dynamics can still be followed exactly. Cellular automata have been used in statistical mechanics and spin models~\cite{Wolfram1983CAStatMech,DomanyKinzel1984CAIsing,Rujan1987CAStatMech,Sfairopoulos2026CA,Sfairopoulos2025NonlinearCA}, and in exactly solvable interacting lattice models~\cite{MedenjakKlobasProsen2017Diffusion,KlobasMedenjakProsen2018Crossover,Medenjak2019Hardcore}.

Recently, spacetime histories generated by deterministic cellular automata have been represented as configurations of zero energy under local parent or constraint Hamiltonians~\cite{Sfairopoulos2026CA}. In this formulation, local Hamiltonian terms assign zero energy to histories that obey the CA rule, while local rule violations are penalized by a finite positive energy. This maps deterministic CA dynamics to a constrained spin problem, where the classical ground states and their response to quantum perturbations can be studied in the same Hamiltonian description~\cite{Sfairopoulos2025NonlinearCA}. This approach has been used to study properties of the ground states of spin models derived from cellular automata, their response to a transverse field, and, more recently, order-by-disorder selection associated with defects~\cite{Sfairopoulos2026CA,Sfairopoulos2025NonlinearCA}.

The ground states and responses to transverse fields of spin models derived from cellular automata have been studied for chosen parent Hamiltonians~\cite{Sfairopoulos2026CA,Sfairopoulos2025NonlinearCA}. The same valid full-time histories can be reproduced by different local parent Hamiltonians~\cite{Sfairopoulos2026CA}. We compare two parent Hamiltonians for the same reversible brickwork dynamics: the full-step parent stores only the full-time states, while the half-step parent also stores the intermediate states. The intermediate states can be reconstructed from a valid full-time history, so omitting them loses no information about the valid classical histories. We investigate whether replacing the elementary constraints by the composed full-step constraints also preserves the selection produced by a uniform weak transverse field. This matters when the selected configurations are interpreted as a consequence of the CA dynamics. Reproducing the classical histories alone is not sufficient to determine this selection, since the energy penalties assigned to local rule violations also affect the relative energy shifts between histories.

We determine the relative energy shifts at second order from the local defects of the two parent Hamiltonians. For any reversible two-site rule, a defect at one site in the half-step parent costs $2J$, giving the same diagonal correction for every valid history. In the full-step parent, the defect costs are $2J$ or $3J$, depending on how the rule maps the changed input pair. These costs define the pair stiffness functional $K_U$, which gives the complete relative effective Hamiltonian at second order for $M\ge3$.

We evaluate the construction using two reversible cellular automata (RCA) with three states from the atlas of rules that preserve the vacuum by Sharipov \emph{et al.}~\cite{Sharipov2026RCA}. The first is the hardcore vacancy swap rule with two particle species~\cite{Medenjak2019Hardcore}. When vacancies are absent, its dynamics at zero field is already static, while the full-step parent favors independent pairs with equal charges under the weak perturbation. The second is a charge swap rule. In this case, the vacuum pair has zero stiffness, so full occupancy is not selected by the unconstrained problem; when vacancies are absent, the full-step parent favors pairs with opposite charges on the even bricks. A finite vacancy penalty isolates histories without vacancies as the ground manifold and shows that the effective coupling is produced by virtual vacancy excursions. The results for pair selection are obtained at second order for finite periodic spacetime systems with $L=2N$ spatial sites and $M\ge3$ full time steps. Within full occupancy, $2^{L/2}$ hardcore histories remain degenerate, while the charge swap rule selects two or four histories, depending on $N$ and $M$. Splitting beyond second order and thermodynamic phases are not studied here.

\section{Two parent encodings of the same reversible dynamics}

\subsection{Reversible update on two sites}

Let $X$ be a finite alphabet with $|X|=q$. We consider an even periodic chain of length
\[
L=2N,
\]
with configurations
\[
s=(s_0,\ldots,s_{L-1})\in X^L.
\]
A local reversible rule is a bijection
\[
U:X^2\to X^2,
\qquad
U(a,b)=\bigl(U_L(a,b),U_R(a,b)\bigr).
\]
The even half-step $E_U$ applies $U$ to the disjoint bonds $(2j,2j+1)$, while the odd half-step $O_U$ acts on $(2j+1,2j+2)$, with all site labels taken modulo $L$~\cite{Margolus1984PhysicsLike,ToffoliMargolus1990}. The full reversible CA map is
\[
V_U=O_U\circ E_U.
\]
Since $U$ is bijective, $E_U$, $O_U$, and $V_U$ are bijections of $X^L$.

A spacetime configuration is an arbitrary assignment of alphabet symbols to the explicit spacetime sites. If all local update constraints are satisfied, the configuration is a valid CA history; otherwise it contains one or more rule violations. For $M$ full time steps, the full-step parent contains $ML$ explicit sites, whereas the half-step parent contains $2ML$ because it also keeps the intermediate layers. The two parents are therefore defined on different spacetime configuration spaces, even though their valid full-time histories correspond one-to-one.

\subsection{Half-step parent}

The half-step parent retains every intermediate brickwork layer as an explicit set of spacetime variables. Its spacetime variables are
\[
s_{i,\tau}\in X,
\qquad
(i,\tau)\in \mathbb Z_L\times \mathbb Z_{2M}.
\]
At half-time $\tau$, the active bonds satisfy $i+\tau\equiv 0\pmod 2$. The classical half-step parent is
\begin{equation}
H^{\rm cl}_{\rm bw}
=
J\sum_{\tau=0}^{2M-1}
\sum_{\substack{i\in\mathbb Z_L\\ i+\tau\equiv 0\,({\rm mod}\,2)}}
\left[1-
\delta_{(s_{i,\tau+1},s_{i+1,\tau+1}),\,U(s_{i,\tau},s_{i+1,\tau})}
\right].
\label{eq:Hbw-classical}
\end{equation}
All time indices are periodic modulo $2M$. Each local term involves two input sites and two output sites of one elementary brick.

\subsection{Full-step parent}

\begin{figure}[htbp]
\centering
\includegraphics[width=0.99\linewidth]{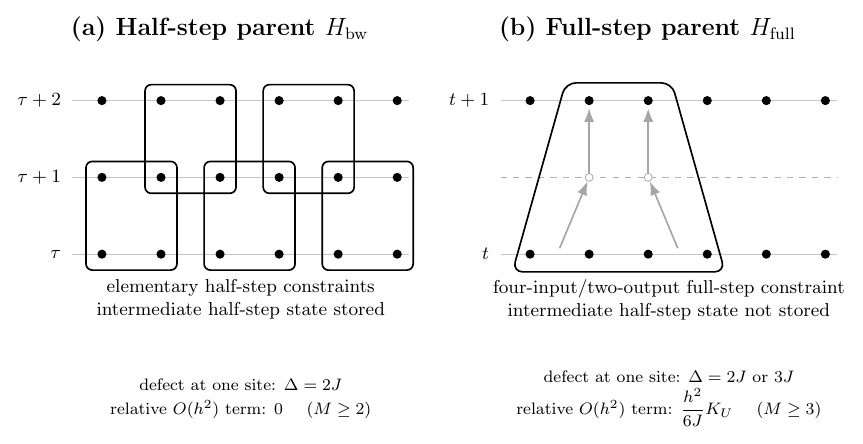}
\caption{Half- and full-step parents for the same reversible brickwork dynamics. The half-step parent keeps the intermediate half-step state explicitly, whereas the full-step parent checks the composed update between full-time states. Both give the same valid full-time histories. The defect energies and relative corrections at second order are also given for both cases.}
\label{fig:parents}
\end{figure}

The full-step parent uses only full-time states
\[
s_{i,t}\in X,
\qquad
(i,t)\in \mathbb Z_L\times \mathbb Z_M.
\]
The half-step parent keeps the intermediate half-step state as a separate layer, while the full-step parent does not. For a valid full-time history, this intermediate state between $t$ and $t+1$ is obtained by applying $E_U$ to the state at time $t$. For four adjacent inputs
\[
(a,b,c,d)=(s_{2j,t},s_{2j+1,t},s_{2j+2,t},s_{2j+3,t}),
\]
the even half-step produces $U(a,b)$ and $U(c,d)$, and the odd half-step acts on the middle pair
\[
\bigl(U_R(a,b),U_L(c,d)\bigr).
\]
Define the full-step local map
\begin{equation}
G_U(a,b,c,d)
=
U\bigl(U_R(a,b),U_L(c,d)\bigr).
\label{eq:GU}
\end{equation}
The full-step parent is
\begin{equation}
H^{\rm cl}_{\rm full}
=
J\sum_{t=0}^{M-1}
\sum_{j=0}^{N-1}
\left[1-
\delta_{(s_{2j+1,t+1},s_{2j+2,t+1}),\,G_U(s_{2j,t},s_{2j+1,t},s_{2j+2,t},s_{2j+3,t})}
\right].
\label{eq:Hfull-classical}
\end{equation}
All time indices are periodic modulo $M$. The half-step parent checks each elementary brick update at every half-time layer, while the full-step parent checks the composed full-step update directly. A full-step constraint compares four input sites with two output sites, whereas an elementary half-step constraint compares two input sites with two output sites. Figure~\ref{fig:parents} summarizes the two parent descriptions and their weak field defect energies.

A configuration of zero energy of the half-step parent satisfies every elementary brick update. Keeping only the full-time states therefore gives
\[
s_{t+1}=V_U(s_t),
\]
which is the condition for zero energy of the full-step parent. Conversely, starting from a valid full-step history, the intermediate half-step state is obtained by applying $E_U$ to each full-time state. The two parents therefore have a one-to-one correspondence between their valid full-time histories.

In either parent, temporal periodicity requires
\[
V_U^M(s_0)=s_0,
\]
and the common number of valid histories is
\[
N_0(L,M)=|\Fix(V_U^M)|.
\]
Thus $N_0(L,M)$ counts periodic histories with a distinguished starting full-time row, or equivalently their starting full-time states, rather than distinct cycles modulo time translation. The two parents agree on the valid periodic histories, but the rule violations generated by the perturbation have different energy costs.

\section{Perturbation theory and connectivity between histories}
\label{sec:weak-field-theory}

\subsection{Local transverse field and energy shifts at second order}

At each explicit spacetime site $r$, let the local vector space be spanned by the orthonormal basis $\{|a\rangle_r:a\in X\}$. The tensor product over all spacetime sites defines the auxiliary Hilbert space used for the quantum perturbation. Each classical spacetime configuration corresponds to one product state in this basis, and the penalty Hamiltonian $H_0$ is diagonal in this basis.

We choose the uniform transverse term symmetric under permutations of the local states used in the quantum $q$-state Potts model~\cite{Lajko2023Potts},
\begin{equation}
H_1=-\sum_r\sum_{\substack{a,b\in X\\a\neq b}} |a\rangle_r\langle b|,
\label{eq:H1-general}
\end{equation}
which connects every pair of distinct local basis states with the same amplitude.

The sum over $r$ runs over the explicit spacetime sites of the parent under consideration. We apply the same local form of the transverse perturbation separately to each parent. The perturbed full-step Hamiltonian is not obtained by eliminating the intermediate quantum degrees of freedom from the perturbed half-step Hamiltonian.

After identifying the alphabet with $\mathbb Z_q$ and defining the local shift $\mathsf X_r|a\rangle_r=|a+1\ ({\rm mod}\ q)\rangle_r$, Eq.~\eqref{eq:H1-general} can be written as
\begin{equation}
H_1=-\sum_r\sum_{m=1}^{q-1}\mathsf X_r^m.
\label{eq:H1-clock}
\end{equation}
For $q=2$, Eq.~\eqref{eq:H1-general} reduces to the standard term representing a transverse field $-\sum_r\sigma_r^x$. For $q=3$, it becomes $-\sum_r(\mathsf X_r+\mathsf X_r^\dagger)$, which is also the usual clock transverse term at $q=3$. For the half-step parent, the diagonal correction derived below is independent of history under this uniform field. Transition amplitudes that depend on the site or symbol would leave the defect denominators unchanged but could make the correction at second order history dependent.

For
\begin{equation}
H=H_0+hH_1,
\label{eq:perturbed-H}
\end{equation}
let $\mathcal G$ be the ground subspace of $H_0$, let $P$ project onto $\mathcal G$, and set $Q=1-P$. Standard degenerate perturbation theory and the Schrieffer--Wolff construction give~\cite{SchriefferWolff1966,Kato1995,Bravyi2011SW}
\[
H_{\rm eff}=E_0P+H_{\rm eff}^{(1)}+H_{\rm eff}^{(2)}+O(h^3),
\qquad E_0=0,
\]
with
\begin{equation}
H_{\rm eff}^{(1)}=hPH_1P,
\label{eq:Heff1}
\end{equation}
and
\begin{equation}
H_{\rm eff}^{(2)}
=
h^2PH_1Q\,(E_0-QH_0Q)^{-1}QH_1P.
\label{eq:Heff2}
\end{equation}
For a valid history $\mu$, we define the energy cost of replacing $a=s_\mu(r)$ at one explicit spacetime site by $b\neq a$ as
\begin{equation}
\Delta_\mu(r:a\to b)
=
\langle\mu_{r:a\to b}|H_0|\mu_{r:a\to b}\rangle.
\label{eq:defect-cost}
\end{equation}
When the off-diagonal matrix elements at second order between distinct valid histories vanish, the energy shift at second order of $\mu$ is
\begin{equation}
\Delta E_\mu^{(2)}=-h^2S_\mu,
\label{eq:second-order-softness-shift}
\end{equation}
with
\begin{equation}
S_\mu=
\sum_r\sum_{\substack{b\in X\\b\neq s_\mu(r)}}
\frac{1}{\Delta_\mu(r:s_\mu(r)\to b)}.
\label{eq:softness-general}
\end{equation}
$S_\mu$ measures the inverse energy costs of the virtual defects at one site that can be reached from $\mu$ by one application of $H_1$. A larger $S_\mu$ gives a more negative diagonal energy shift at second order.

\subsection{History-distance bounds}
\label{sec:history-distance-bounds}

For two complete histories $\mu$ and $\nu$, define the ambient spacetime Hamming distance
\begin{equation}
\distH(\mu,\nu)=\left|\{r:s_\mu(r)\neq s_\nu(r)\}\right|.
\label{eq:history-hamming}
\end{equation}
A single application of $H_1$ connects a spacetime configuration only to configurations that differ at one spacetime site. A process with $n$ applications of $H_1$ can connect two histories only when their Hamming distance is at most $n$. The corresponding distance argument has also been used in perturbative studies of spin models derived from CA~\cite{Sfairopoulos2025NonlinearCA}.

For the reversible dynamics considered here, the two parent descriptions give explicit finite size bounds. Any full-time row determines the complete full-step history through the bijective map $V_U$. Two distinct valid histories cannot share a complete full-time row, because the bijective map $V_U$ determines both the forward and backward evolution from that row. Since there are $M$ full-time rows,
\begin{equation}
\distH^{\rm full}(\mu,\nu)\ge M.
\label{eq:distance-full}
\end{equation}
Equation~\eqref{eq:distance-full} implies $PH_1P=0$ for the full-step parent when $M\ge2$, because a single application of $H_1$ cannot connect two distinct valid histories. For $M=1$, distinct fixed histories can differ at a single site, so $PH_1P$ need not vanish. We therefore restrict the full-step analysis that follows to $M\ge2$.

A half-step history contains $2M$ half-time rows. Since every half-step map is bijective, two distinct valid histories differ on every half-time row, giving
\begin{equation}
\distH^{\rm bw}(\mu,\nu)\ge2M,
\label{eq:distance-bw}
\end{equation}
Equation~\eqref{eq:distance-bw} gives $PH_1P=0$ for every $M\ge1$. More generally, $n$ applications of $H_1$ can connect two histories only when $n\ge\distH(\mu,\nu)$. Therefore, the effective Hamiltonian at second order is diagonal in the classical-history basis for the half-step parent when $M\ge2$ and for the full-step parent when $M\ge3$. At full-step $M=2$, the diagonal formulas for counting defects remain exact entry by entry, but tunneling at second order between distinct histories can occur.

\section{Second-order defect costs in the two parent encodings}

\subsection{Uniform half-step defect cost}

For the half-step parent, a defect at one site affects exactly two elementary constraints. The defect site is an output of one incoming brick and an input of one outgoing brick, and no other elementary constraint contains that site. Since $U$ is bijective, both constraints are violated. Therefore
\begin{equation}
\Delta_{\rm bw}=2J
\label{eq:halfstep-cost}
\end{equation}
for every reversible rule on two sites, every valid history, and every nontrivial change at one site.

For the transverse field in Eq.~\eqref{eq:H1-general}, the half-step parent contains $2ML$ explicit spacetime sites, and each site has $q-1$ possible defect channels. Since every channel has the same energy cost $2J$,
\begin{equation}
S_\mu^{\rm bw}
=
2ML(q-1)\frac{1}{2J}
=
\frac{(q-1)ML}{J},
\qquad
\Delta E_\mu^{(2),{\rm bw}}
=-\frac{(q-1)ML}{J}h^2.
\label{eq:Sbw-general}
\end{equation}
The diagonal correction in Eq.~\eqref{eq:Sbw-general} is the same for every valid history of the half-step parent.

\subsection{Full-step pair stiffness}

For the full-step parent, a defect at one site always violates one incoming full-step constraint. It also changes one coordinate of a pair entering an even brick $p=(a,b)$, producing $p'$ with $\distH(p,p')=1$. Let
\[
U(p)=(c,d),\qquad U(p')=(c',d').
\]
Since $U$ is bijective, $U(p')\neq U(p)$. The two output pairs can differ in one coordinate, $(c',d)$ or $(c,d')$, with $\distH=1$, or in both coordinates, $(c',d')$, with $\distH=2$. Each changed output coordinate violates one outgoing full-step constraint. For $L=2N\ge4$ and $M\ge2$, the corresponding full-step defect cost is therefore
\begin{equation}
\Delta_{\rm full}
=\left[1+\distH\bigl(U(p),U(p')\bigr)\right]J
=2J\ \text{or}\ 3J.
\label{eq:fullstep-cost}
\end{equation}

For a local pair $p$, we define
\begin{equation}
r_U(p)
=
\left|
\left\{
 p'\in X^2:
 \distH(p,p')=1,\;
 \distH\bigl(U(p),U(p')\bigr)=2
\right\}
\right|.
\label{eq:rU-general}
\end{equation}
Thus $r_U(p)$ counts the $3J$ defect channels associated with $p$. The remaining $2(q-1)-r_U(p)$ channels cost $2J$.

A local pair $p=(a,b)$ has $2(q-1)$ possible changes of one coordinate: $q-1$ changes of $a$ and $q-1$ changes of $b$. There are $(q-1)^2$ pairs that differ from $U(p)$ in both coordinates. Since $U$ is bijective, different input pairs have different images. Therefore
\begin{equation}
0\le r_U(p)\le \min\{2(q-1),(q-1)^2\}.
\label{eq:rU-bound}
\end{equation}

For a valid full-step history $\mu$, let $C_\mu(p)$ count the occurrences of pair $p$ on the inputs of even bricks. There are $N$ even bricks in each of the $M$ full-time rows, so
\begin{equation}
\sum_{p\in X^2}C_\mu(p)=NM.
\label{eq:C-count-normalization}
\end{equation}
At each occurrence of $p$, $r_U(p)$ defect channels cost $3J$, while the remaining $2(q-1)-r_U(p)$ channels cost $2J$. The corresponding sum at second order is therefore
\begin{align}
S_\mu^{\rm full}
&=
\sum_{p\in X^2} C_\mu(p)
\left[
\frac{2(q-1)-r_U(p)}{2J}
+
\frac{r_U(p)}{3J}
\right]
\notag\\
&=
\frac{1}{J}
\left[
(q-1)NM
-
\frac{1}{6}\sum_{p\in X^2}C_\mu(p)r_U(p)
\right].
\label{eq:Sfull-general}
\end{align}
The remaining term defines the pair stiffness functional
\begin{equation}
K_U(\mu)=\sum_{p\in X^2}C_\mu(p)r_U(p).
\label{eq:KU-general}
\end{equation}
The first term in Eq.~\eqref{eq:Sfull-general} is the same for every history. A smaller $K_U(\mu)$ gives a larger $S_\mu$ and a more negative energy shift at second order.

For $M\ge3$, the distance bound of Sec.~\ref{sec:history-distance-bounds} excludes couplings between distinct histories at second order. After removing the common contribution independent of history, the complete effective Hamiltonian at second order is
\begin{equation}
H_{{\rm eff,rel}}^{(2)}|\mu\rangle
=
\frac{h^2}{6J}
K_U(\mu)|\mu\rangle
=
\frac{h^2}{6J}
\left[
\sum_{t=0}^{M-1}\sum_{j=0}^{N-1}
r_U(s^\mu_{2j,t},s^\mu_{2j+1,t})
\right]|\mu\rangle.
\label{eq:Heff-classical-stiffness}
\end{equation}
At $M=2$, the same return processes involving one defect still give the diagonal entries $h^2K_U(\mu)/(6J)$. Two applications of $H_1$ can also connect distinct histories at Hamming distance two, so additional off-diagonal terms may occur.

\begin{figure}[htbp]
\centering
\includegraphics[width=0.94\linewidth]{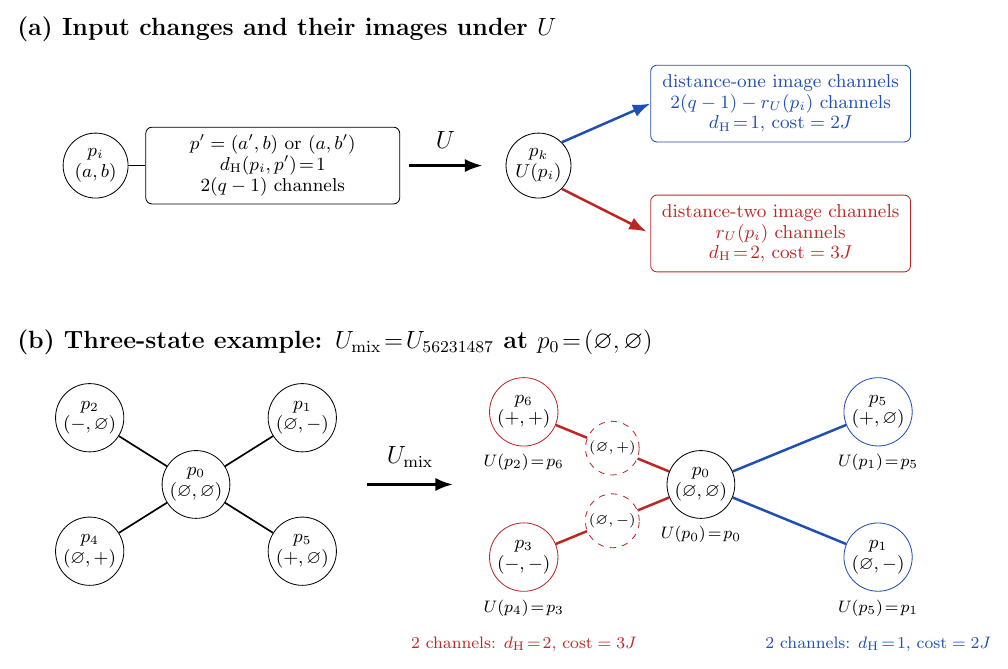}
\caption{Local origin of the full-step pair stiffness. (a) The $2(q-1)$ changes of one coordinate of an input pair are mapped by $U$ into distance-one and distance-two output channels, with defect costs $2J$ and $3J$, respectively. Either input coordinate can lead to either output class; the result depends on the rule and the particular replacement. (b) For $U_{\rm mix}=U_{56231487}$ at $p_0=(\vac,\vac)$, two of the four channels have distance two, giving $r_{U_{\rm mix}}(p_0)=2$. The dashed vertices represent the intermediate step.}
\label{fig:defect-costs}
\end{figure}

Figure~\ref{fig:defect-costs} illustrates the local channel counting that defines $r_U(p)$. For a given input pair, the $2(q-1)$ possible defects at one site are separated into $2J$ and $3J$ channels according to whether their images under $U$ differ from $U(p)$ in one or two coordinates. In the example with three states of Fig.~\ref{fig:defect-costs}(b), two of the four channels have each cost, giving $r_{U_{\rm mix}}(\vac,\vac)=2$.

\section{Rules with three states}

\subsection{Alphabet and rule convention}

For the rules considered below, we use the alphabet
\[
X=\{\vac,-,+\},
\]
with stable vacuum $U(\vac,\vac)=(\vac,\vac)$. The nine local pairs are labeled as shown in Table~\ref{tab:pair-labels}.

\begin{table}[htbp]
\centering
\begin{tabular}{c|c@{\qquad}c|c@{\qquad}c|c}
\toprule
label & pair & label & pair & label & pair \\
\midrule
0 & $(\vac,\vac)$ & 3 & $(-,-)$ & 6 & $(+,+)$ \\
1 & $(\vac,-)$ & 4 & $(\vac,+)$ & 7 & $(-,+)$ \\
2 & $(-,\vac)$ & 5 & $(+,\vac)$ & 8 & $(+,-)$ \\
\bottomrule
\end{tabular}
\caption{Pair-label convention for the rules with three states.}
\label{tab:pair-labels}
\end{table}

A reversible rule fixing the vacuum is a permutation of the nonvacuum pair labels,
\[
U(p_i)=p_{\sigma_U(i)},\qquad i=1,\ldots,8,
\qquad U(p_0)=p_0.
\]
The rule string $N_1\cdots N_8$ used by Sharipov \emph{et al.}~\cite{Sharipov2026RCA} is the permutation table $\sigma_U(i)=N_i$. Thus $U_{56231487}$ means $U(p_1)=p_5$, $U(p_2)=p_6$, $U(p_3)=p_2$, and so on; $U_{12345678}$ is the identity rule in this labeling.

\subsection{Stiffness vectors for the selected rules}

We choose four specific rules from the atlas of reversible cellular automata with three states by Sharipov \emph{et al.}~\cite{Sharipov2026RCA}:
\[
\Umix\equiv U_{56231487},\qquad
\Ustr\equiv U_{43162578},\qquad
\Uhc\equiv U_{21354678},\qquad
\Ucs\equiv U_{45321687}.
\]
Each rule has a specific role below. $\Umix$ is used as the concrete example of channel counting in Fig.~\ref{fig:defect-costs} and Appendix~\ref{app:stiffness-algorithm}. $\Ustr$ is used in Sec.~\ref{sec:validation} to test the off-diagonal $M=2$ effective matrix. The hardcore vacancy swap rule $\Uhc$ and the charge swap rule $\Ucs$ are the two physical examples developed in the following sections.

For the pair labels $p_i$ in Table~\ref{tab:pair-labels}, we write
\[
q_{U,i}\equiv r_U(p_i),\qquad C_{\mu,i}\equiv C_\mu(p_i).
\]
Here $q_{U,i}$ counts the channels of cost $3J$ from a single defect in pair $p_i$, while $C_{\mu,i}$ counts occurrences of $p_i$ on the even bricks of history $\mu$. Applying the definition of $r_U$ to all nine pairs gives the stiffness vectors in Table~\ref{tab:stiffness-vectors}. The calculation of the complete stiffness vector for $\Umix$ is given in Appendix~\ref{app:stiffness-algorithm}.

\begin{table}[htbp]
\centering
\small
\begin{tabular}{c|c|c}
\toprule
name & rule string & $q_U=(q_{U,0},\ldots,q_{U,8})$ \\
\midrule
$\Umix$ & $56231487$ & $(2,2,3,2,3,2,2,2,2)$ \\
$\Ustr$ & $43162578$ & $(2,1,1,1,1,1,1,2,2)$ \\
$\Uhc$ & $21354678$ & $(0,1,1,0,1,1,0,2,2)$ \\
$\Ucs$ & $45321687$ & $(0,2,2,2,3,3,2,1,1)$ \\
\bottomrule
\end{tabular}
\caption{Full-step pair stiffness vectors for the four selected RCA rules with three states. The numerical strings follow Ref.~\cite{Sharipov2026RCA}; the mnemonic names are used in the text.}
\label{tab:stiffness-vectors}
\end{table}

Using the pair counts $C_{\mu,i}$ and the stiffness vectors in Table~\ref{tab:stiffness-vectors},
\begin{equation}
K_U(\mu)=\sum_{i=0}^{8}C_{\mu,i}q_{U,i}.
\label{eq:KU-three-state}
\end{equation}
Equation~\eqref{eq:KU-three-state} gives
\begin{equation}
\begin{aligned}
K_{\rm mix}(\mu)&=2NM+C_{\mu,2}+C_{\mu,4},\\
K_{\rm str}(\mu)&=NM+C_{\mu,0}+C_{\mu,7}+C_{\mu,8},\\
K_{\rm hc}(\mu)&=C_{\mu,1}+C_{\mu,2}+C_{\mu,4}+C_{\mu,5}+2C_{\mu,7}+2C_{\mu,8},\\
K_{\rm cs}(\mu)&=2NM-2C_{\mu,0}+C_{\mu,4}+C_{\mu,5}-C_{\mu,7}-C_{\mu,8}.
\end{aligned}
\label{eq:K-representative-rules}
\end{equation}
These functionals determine the diagonal corrections at second order for each rule in the full-step parent. If all entries of a stiffness vector were equal, $K_U(\mu)$ would be the same for every valid history because $\sum_i C_{\mu,i}=NM$, and no relative diagonal selection would occur. The hardcore vacancy swap and charge swap cases are developed next.

\section{Hardcore vacancy swap rule \texorpdfstring{$\Uhc$}{Uhc}}
\label{sec:hardcore-rule}

\subsection{Hardcore dynamics}

The hardcore vacancy swap rule $\Uhc$ was studied in Refs.~\cite{MedenjakKlobasProsen2017Diffusion,KlobasMedenjakProsen2018Crossover,Medenjak2019Hardcore}. The term hardcore refers to the exclusion already built into the alphabet: each site is vacant or contains a single particle of either species. The symbols $+$ and $-$ denote the two particle species, while $\vac$ denotes a vacancy. Its local map swaps a particle with a neighboring vacancy,
\[
(\vac,\pm)\leftrightarrow(\pm,\vac),
\]
and leaves occupied pairs fixed.

To describe the occupation dynamics independently of the $+$ and $-$ labels, define
\[
n_i=\mathbf 1_{s_i\neq\vac}.
\]
Thus $n_i=0$ for a vacancy and $n_i=1$ for either particle species. Separating the occupations of the even and odd sublattices as
\[
e_j=n_{2j},\qquad o_j=n_{2j+1},
\]
one full brickwork step gives
\begin{equation}
e'_j=e_{j-1},\qquad o'_j=o_{j+1}.
\label{eq:hardcore-ballistic-shifts}
\end{equation}
The relations in Eq.~\eqref{eq:hardcore-ballistic-shifts} determine the motion of the occupied sites. The same dynamics can be viewed in two equivalent ways: the occupation trajectories pass through one another, while the $+$ and $-$ particles do not cross and therefore preserve their cyclic order~\cite{Medenjak2019Hardcore,Jepsen1965HardRods}. This distinction becomes important for periodic histories. After $M$ full steps, the occupation pattern may return to its initial configuration while the ordered sequence of $+$ and $-$ species is cyclically permuted. A valid periodic history requires the species assignment to close as well. Appendix~\ref{app:hardcore-count} gives the resulting exact count.

\begin{figure}[htbp]
\centering
\includegraphics[width=0.68\linewidth]{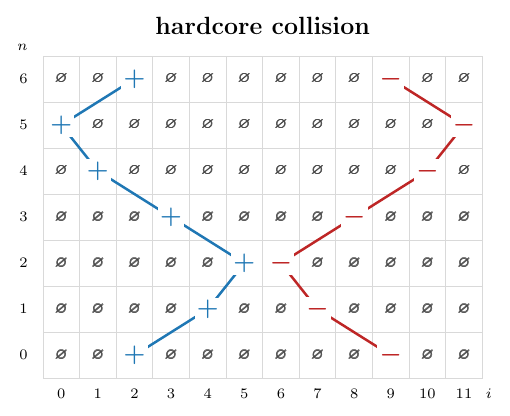}
\caption{One complete period, closing at $n=6$, of particle motion for $\Uhc$, with physical site index $i$ and full brickwork step index $n$. The particles are adjacent at $n=2$ and again at $n=5$ across the periodic spatial boundary; their trajectories reverse at both collisions.}
\label{fig:hardcore-worldlines}
\end{figure}

Figure~\ref{fig:hardcore-worldlines} shows one complete period of this motion, closing at $n=6$, where $n$ is the full brickwork step index and $i$ is the physical site index. The plot focuses on the freely propagating $+$ and $-$ particles. When the two particles occupy adjacent sites, their trajectories reverse rather than pass through one another. This occurs at $n=2$ and again at $n=5$ across the periodic spatial boundary.

When there are no vacancies, every occupied pair is fixed by $\Uhc$, so any assignment of $+$ and $-$ to the $L$ sites is static. The sector with full occupancy therefore contains
\begin{equation}
\Omega_{\rm full-occ}^{(0)}=2^L
\label{eq:hardcore-fullocc-degeneracy}
\end{equation}
valid histories for every temporal circumference $M$.

\subsection{Selection within full occupancy}

We analyze the hardcore rule within full occupancy, without adding a vacancy penalty. The weak field distinguishes at second order among the $2^L$ histories with full occupancy. In this sector, the only pairs on even bricks are
\[
(-,-),\qquad (+,+),\qquad (-,+),\qquad (+,-).
\]
From the stiffness vector of $\Uhc$ in Table~\ref{tab:stiffness-vectors}, the pairs with equal charges have zero stiffness, while the pairs with opposite charges have stiffness two. Thus
\begin{equation}
K_{\rm hc}^{\rm full-occ}(\mu)=2\bigl(C_{\mu,7}+C_{\mu,8}\bigr).
\label{eq:hardcore-K-fullocc}
\end{equation}
For $M\ge3$, the full-step effective Hamiltonian is diagonal in the history basis at second order, so this already shows that the weak field favors pairs with equal charges on the even bricks over pairs with opposite charges. The unconstrained problem with the weak field does not by itself select full occupancy.

The preference comes from the virtual defects produced by the transverse field. Let $\alpha,\beta\in\{+,-\}$ with $\alpha\neq\beta$. For a pair with equal charges $(\alpha,\alpha)$, the four changes at one site are
\[
(\alpha,\alpha)\rightarrow
(\beta,\alpha),\quad
(\alpha,\beta),\quad
(\vac,\alpha),\quad
(\alpha,\vac).
\]
The two occupied pairs are fixed by $\Uhc$, while the pairs containing vacancies are swapped. In all four cases, the resulting output differs from $\Uhc(\alpha,\alpha)=(\alpha,\alpha)$ at only one site. All four virtual defects therefore cost $2J$.

For a pair with opposite charges $(\alpha,\beta)$, the four changes at one site are
\[
(\alpha,\beta)\rightarrow
(\beta,\beta),\quad
(\alpha,\alpha),\quad
(\vac,\beta),\quad
(\alpha,\vac).
\]
The first two channels again give outputs at Hamming distance one and cost $2J$. The two vacancy channels are instead mapped as
\[
(\vac,\beta)\rightarrow(\beta,\vac),
\qquad
(\alpha,\vac)\rightarrow(\vac,\alpha).
\]
Relative to $\Uhc(\alpha,\beta)=(\alpha,\beta)$, both outputs have Hamming distance two, so these two virtual defects cost $3J$. Since a diagonal process at second order contributes $-h^2/\Delta$, the local energy corrections are
\begin{equation}
\begin{aligned}
E_{\rm same}^{(2),\rm loc}
&=-h^2\frac{4}{2J}
=-\frac{2h^2}{J},\\
E_{\rm opp}^{(2),\rm loc}
&=-h^2\left(\frac{2}{2J}+\frac{2}{3J}\right)
=-\frac{5h^2}{3J},\\
E_{\rm opp}^{(2),\rm loc}-E_{\rm same}^{(2),\rm loc}
&=\frac{h^2}{3J}>0.
\end{aligned}
\label{eq:hardcore-local-energy-comparison}
\end{equation}
The channels that change charge are identical in the two cases, so the energy difference comes entirely from the virtual states containing vacancies.

The minimum stiffness is obtained when every even brick has a pair with equal charges. Each even brick can independently be either
\[
(-,-)\qquad\text{or}\qquad(+,+).
\]
Since there are $N=L/2$ even bricks, the original $2^L$ histories with full occupancy are reduced at second order to
\begin{equation}
\Omega_{\rm sel}=2^N=2^{L/2}.
\label{eq:hardcore-selected-degeneracy}
\end{equation}
At second order, changing any selected even brick from $(-,-)$ to $(+,+)$, or vice versa, leaves the energy unchanged independently of the choices on the other bricks. The selected set therefore retains the residual entropy density $(1/2)\log 2$. Any further distinction between these $2^N$ histories must arise beyond $O(h^2)$ or from additional perturbations.

\section{Charge selection through virtual vacancies for the charge swap rule \texorpdfstring{$\Ucs$}{Ucs}}
\label{sec:rule453}

For the charge swap rule, the local stiffness values relevant to the vacuum and fully occupied pairs are
\[
r_{\Ucs}(\vac,\vac)=0,\qquad
r_{\Ucs}(+,+)=r_{\Ucs}(-,-)=2,\qquad
r_{\Ucs}(+,-)=r_{\Ucs}(-,+)=1.
\]
The zero stiffness of the vacuum pair means that full occupancy is not selected by the unconstrained correction at second order. Within full occupancy, however, the weak field favors pairs with opposite charges on the even bricks over pairs with equal charges. In this section we take $M\ge3$, for which the full-step effective Hamiltonian is diagonal in the history basis at second order.

\subsection{Selection of opposite charges within full occupancy}

Within full occupancy the local rule is the swap $U(a,b)=(b,a)$. Define
\begin{equation}
A_{\rm opp}(\mu)=C_{\mu,7}+C_{\mu,8},
\label{eq:Aopp}
\end{equation}
which counts the even bricks with opposite charges in a valid history $\mu$. Using the charge swap functional in Eq.~\eqref{eq:K-representative-rules} and restricting it to the labels $3,6,7,8$ gives
\begin{equation}
K_{\rm cs}^{\rm full-occ}(\mu)
=2(C_{\mu,3}+C_{\mu,6})+(C_{\mu,7}+C_{\mu,8})
=2NM-A_{\rm opp}(\mu).
\label{eq:K-cs-full}
\end{equation}
The minimum stiffness is therefore obtained by maximizing the number of even bricks with opposite charges. With $+\mapsto\sigma=+1$ and $-\mapsto\sigma=-1$,
\begin{equation}
H_{\rm cs,full-occ}^{(2),\rm rel}
\doteq
\frac{h^2}{12J}
\sum_{t,j}\sigma_{2j,t}\sigma_{2j+1,t}.
\label{eq:cs-ising-zero}
\end{equation}
The positive coefficient favors opposite charges on every even brick. Full occupancy is not selected by the unconstrained model itself; Eq.~\eqref{eq:cs-ising-zero} resolves the splitting within that sector.

The minimum on a finite torus is not restricted to the two globally alternating charge patterns. Write $e_j(t)=\sigma_{2j,t}$ and $o_j(t)=\sigma_{2j+1,t}$. Under swap dynamics,
\[
e_j(t)=e_{j-t}(0),\qquad o_j(t)=o_{j+t}(0).
\]
Requiring every even brick to have opposite charge at every time gives $o_j(0)=-e_j(0)$, $e_{j+2}(0)=e_j(0)$, and temporal closure $e_{j+M}(0)=e_j(0)$. Hence the number of histories of minimum stiffness is
\begin{equation}
\Omega_{\rm cs,min}=2^{\gcd(N,2,M)}.
\label{eq:cs-minimum-count}
\end{equation}
Equation~\eqref{eq:cs-minimum-count} gives two histories of minimum stiffness unless both $N$ and $M$ are even, in which case there are four. The additional two have spatial period four. The selected histories are therefore characterized by even bricks with opposite charges at every time, rather than by a unique globally alternating pattern.

Relative to any history of minimum stiffness,
\begin{equation}
E_\mu^{(2)}-E_{\rm min}^{(2)}
=
\frac{h^2}{6J}\left[NM-A_{\rm opp}(\mu)\right],
\label{eq:cs-bad-encounter-zero}
\end{equation}
so each occurrence of a pair with equal charges on an even brick raises the diagonal second-order energy by $h^2/(6J)$.

\subsection{Finite vacancy penalty and the effective coupling}
\label{sec:vacancy-penalty}

Vacancy-containing histories can be separated energetically from the histories with full occupancy by introducing a vacancy penalty,
\begin{equation}
H_0(\lambda)=H^{\rm cl}_{\rm full}+\lambda N_{\rm vac},
\qquad \lambda>0,
\label{eq:H0-lambda}
\end{equation}
where $N_{\rm vac}$ counts vacancy symbols over the explicit full-step spacetime sites. For fixed $\lambda>0$, the zero-energy histories contain no vacancies. We apply the second-order Schrieffer--Wolff expansion introduced in Sec.~\ref{sec:weak-field-theory} at fixed $\lambda>0$, with the transverse field small compared with the energy scales for rule violations and vacancies. The limit $\lambda\to0^+$ is taken only after constructing this fixed-$\lambda$ effective theory. At $\lambda=0$, valid histories containing vacancies reenter the unperturbed ground subspace.

For an occupied brick with equal charges, the four virtual channels comprise two charge changes costing $2J$ and two vacancy channels costing $3J+\lambda$. For a brick with opposite charges, the vacancy channels instead cost $2J+\lambda$ and $3J+\lambda$. This gives
\begin{equation}
\begin{aligned}
S_{\rm same}^{\rm loc}(\lambda)
&=\frac{2}{2J}+\frac{2}{3J+\lambda},\\
S_{\rm opp}^{\rm loc}(\lambda)
&=\frac{2}{2J}+\frac{1}{2J+\lambda}+\frac{1}{3J+\lambda}.
\end{aligned}
\label{eq:Ssame-Sopp-lambda}
\end{equation}
Their difference and the corresponding effective coupling are
\begin{equation}
\begin{aligned}
\delta S(\lambda)
&=S_{\rm opp}^{\rm loc}(\lambda)-S_{\rm same}^{\rm loc}(\lambda)
=\frac{J}{(2J+\lambda)(3J+\lambda)}>0,\\
J_{\rm eff}(\lambda)
&=\frac{h^2}{2}\,\delta S(\lambda)
=\frac{h^2J}{2(2J+\lambda)(3J+\lambda)}.
\end{aligned}
\label{eq:deltaS-Jeff-lambda}
\end{equation}
Thus, up to a constant independent of the history,
\begin{equation}
H_{\rm cs,full-occ}^{(2),\rm rel}(\lambda)
\doteq
J_{\rm eff}(\lambda)
\sum_{t,j}\sigma_{2j,t}\sigma_{2j+1,t}.
\label{eq:Heff-lambda-cs}
\end{equation}
After the fixed-$\lambda$ theory at weak field has been constructed, the vanishing vacancy penalty and large vacancy penalty limits are
\begin{equation}
\lim_{\lambda\to0^+}J_{\rm eff}(\lambda)=\frac{h^2}{12J},
\qquad
J_{\rm eff}(\lambda)\sim\frac{h^2J}{2\lambda^2}\quad(\lambda\to\infty).
\label{eq:Jeff-limits}
\end{equation}
The $\lambda\to0^+$ limit is continuous for diagonal matrix elements within full occupancy. An intermediate state produced by changing one site has denominator $\Delta_e^{(0)}$ if it contains no vacancy and $\Delta_e^{(0)}+\lambda$ if it contains one, with $\Delta_e^{(0)}\in\{2J,3J\}$. The finite sum of these virtual channels therefore approaches the $\lambda=0$ diagonal result term by term. This does not imply continuity of the full effective operator, because the unperturbed ground subspace enlarges at $\lambda=0$.

In the virtual processes at second order, the vacancy intermediates carry denominators $2J+\lambda$ and $3J+\lambda$. Their contributions therefore vanish as $\lambda\to\infty$. The remaining channels that change charge give the same contribution for pairs of equal or opposite charge, so no relative charge selection survives in this limit. Relative to an even brick with opposite charges, a brick with equal charges therefore costs $2J_{\rm eff}(\lambda)$ at second order.

\begin{figure}[htbp]
\centering
\includegraphics[width=0.99\linewidth]{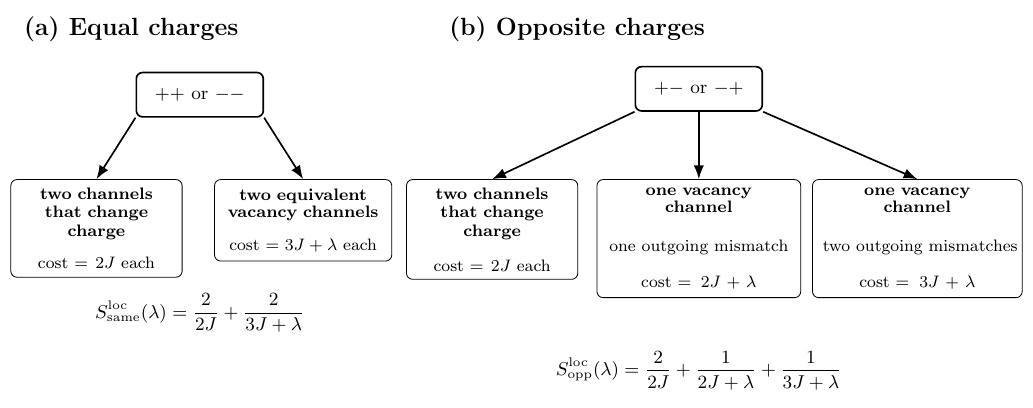}
\caption{Virtual channels for occupied pairs with equal or opposite charges at fixed $\lambda>0$. The channels that change charge are identical in the two sectors. The vacancy channels differ and give $S_{\rm opp}^{\rm loc}(\lambda)>S_{\rm same}^{\rm loc}(\lambda)$.}
\label{fig:453-sector}
\end{figure}

Figure~\ref{fig:453-sector} summarizes the virtual channels. The channels that change charge are identical for pairs with equal and opposite charges. Their difference comes from the vacancy channels: a pair with opposite charges has one $2J+\lambda$ channel and one $3J+\lambda$ channel, whereas both vacancy channels of a pair with equal charges cost $3J+\lambda$.

\section{Microscopic validation of the effective Hamiltonian}
\label{sec:validation}

We validate the perturbative construction on finite periodic spacetime systems in two ways. First, we construct the complete effective matrix $H_{\rm eff}^{(2)}$ at second order from Eq.~\eqref{eq:Heff2} and test the prediction from history distances for different $M$. At $M=2$, distinct valid histories can lie at Hamming distance two, so off-diagonal matrix elements at second order are allowed. Direct construction at $L=4$ gives these off-diagonal terms for $\Ustr$, $\Ucs$, and $\Uhc$, while $\Umix$ happens to remain diagonal. At $M=3$, all four matrices are diagonal, in agreement with the bound in Eq.~\eqref{eq:distance-full}. The accompanying Python calculation constructs these effective matrices for finite systems directly from the four RCA rules.

\begin{figure}[htbp]
\centering
\includegraphics[width=0.90\linewidth]{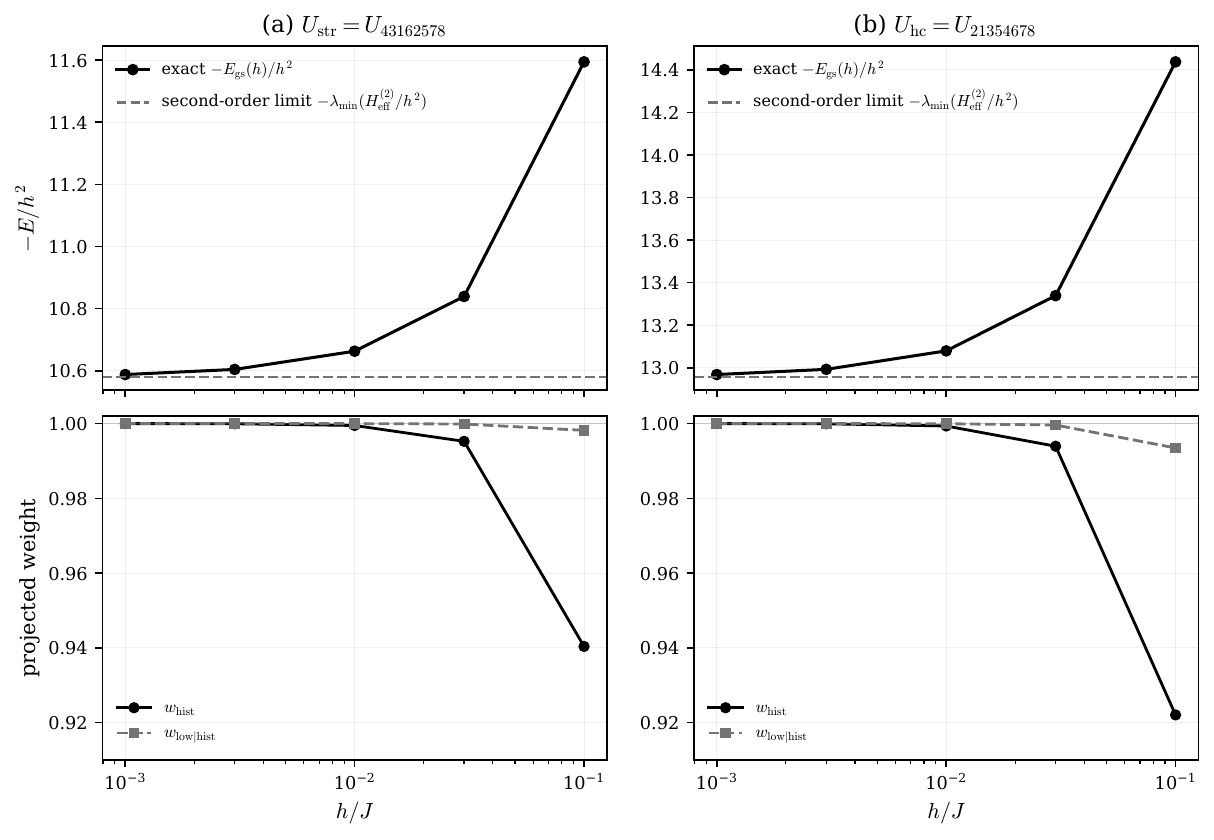}
\caption{Convergence at weak field for $\Ustr$ and $\Uhc$ at $L=4$, $M=2$. Upper panels compare the exact ground state energy with the prediction at second order. Lower panels show the projected weights defined in Eq.~\eqref{eq:validation-weights}.}
\label{fig:finite-field-ed}
\end{figure}

The second check uses the full Hamiltonian at nonzero field. For the full-step parent we diagonalize
\begin{equation}
H_{\rm full}(h)=H_{\rm full}^{\rm cl}+hH_1
\label{eq:validation-full-H}
\end{equation}
at $L=4$ and $M=2$, where the dimension of the auxiliary Hilbert space is $3^8=6561$. The two rules used in Fig.~\ref{fig:finite-field-ed} probe complementary cases. For $\Ustr$, many pairs of distinct $M=2$ histories are separated by Hamming distance two, and the effective matrix at second order therefore has a substantial off-diagonal sector. The hardcore rule $\Uhc$ provides the corresponding check at nonzero field for one of the physical examples studied in Sec.~\ref{sec:hardcore-rule}.

Let $|\psi_{\rm gs}(h)\rangle$ be the exact ground state of Eq.~\eqref{eq:validation-full-H}. Since $PH_1P=0$ at $M=2$, the leading correction to the ground-state energy is second order, and the normalized energy should satisfy
\begin{equation}
-\frac{E_{\rm gs}(h)}{h^2}
\longrightarrow
-\lambda_{\min}\!\left(\frac{H_{\rm eff}^{(2)}}{h^2}\right)
\qquad (h/J\to0).
\label{eq:validation-energy-limit}
\end{equation}
We also monitor how the exact ground state approaches the subspace predicted by perturbation theory. Let $P_{\rm hist}\equiv P$ project onto the subspace of valid histories and let $P_{\rm low}$ project onto the lowest eigenspace of $H_{\rm eff}^{(2)}$ within that subspace. We define
\begin{equation}
\begin{aligned}
w_{\rm hist}
&=\langle\psi_{\rm gs}|P_{\rm hist}|\psi_{\rm gs}\rangle,\\
w_{\rm low|hist}
&=\frac{\langle\psi_{\rm gs}|P_{\rm low}|\psi_{\rm gs}\rangle}{w_{\rm hist}}.
\end{aligned}
\label{eq:validation-weights}
\end{equation}
Figure~\ref{fig:finite-field-ed} shows that the exact normalized energy approaches its predicted value at second order and that both projected weights approach one as $h/J\to0$. The full calculation at nonzero field therefore reproduces both the energy and the lowest eigenspace predicted by the effective theory.

\FloatBarrier

We also test the interaction induced by virtual vacancies in Sec.~\ref{sec:vacancy-penalty} by calculating the four lowest eigenstates of
\begin{equation}
H_{\rm cs}(h,\lambda)=H_{\rm full}^{\rm cl}(\Ucs)+\lambda N_{\rm vac}+hH_1
\label{eq:validation-cs-H}
\end{equation}
at $L=4$ and $M=3$. The full space of $3^{12}=531\,441$ configurations includes vacancies and rule violations. We use $\lambda/J=0.5,1,3,10$ and $h/J=0.01,0.005,0.0025$ for each penalty. The corresponding numerical calculation is provided in the supplementary Python file \texttt{charge\_swap\_m3.py}.

At these sizes, a positive vacancy penalty leaves four zero-energy histories: the two static alternating rows $(+,-,+,-)$ and $(-,+,-,+)$, and the two static uniform rows $(+,+,+,+)$ and $(-,-,-,-)$. At weak field, the four lowest energies $E_1\le E_2\le E_3\le E_4$ separate into a lower pair associated with the alternating histories and an upper pair associated with the uniform histories. We compare the mean energies of these pairs and define the coupling extracted from the full spectrum as
\begin{equation}
G(h,\lambda)=\frac{E_3+E_4-E_1-E_2}{2},
\qquad
\widehat J_{\rm eff}(h,\lambda)=\frac{G(h,\lambda)}{12}.
\label{eq:validation-cs-gap}
\end{equation}
The energy difference removes the common shift. There are $NM=6$ even bricks across the full history, and Eq.~\eqref{eq:Heff-lambda-cs} gives a cost of $2J_{\rm eff}(\lambda)$ at second order for each pair with equal charges. The predicted splitting is therefore $G^{(2)}=12J_{\rm eff}(\lambda)$, so
\begin{equation}
\frac{\widehat J_{\rm eff}(h,\lambda)}{J_{\rm eff}(\lambda)}
\longrightarrow 1
\qquad (h/J\to0,\ \lambda>0\text{ fixed}).
\label{eq:validation-cs-ratio}
\end{equation}

\begin{samepage}
For all four vacancy penalties, the extracted coupling approaches the prediction at second order as the weak field decreases. The relative difference decreases from approximately $1\%$ at $h/J=0.01$ to $0.25\%$ at $h/J=0.0025$. At the smallest field, increasing $\lambda/J$ from $0.5$ to $10$ reduces the coupling by a factor of approximately $18$. The calculated states also approach their corresponding history subspaces, while the numerical residuals remain much smaller than the measured energy splittings. The complete numerical results are provided in the supplementary file \texttt{charge\_swap\_m3\_data.csv}.\par
\end{samepage}

\section{Conclusion and outlook}

We compared half-step and full-step parent Hamiltonians for the same reversible brickwork dynamics. They have the same valid full-time histories, but the local defects generated by a transverse perturbation have different energies. As a result, applying a transverse perturbation of the same local form to each parent produces different responses at second order, even though their valid classical histories are the same.

Within full occupancy, the weak field favors pairs with equal charges on the even bricks for the hardcore vacancy swap rule $\Uhc$ and pairs with opposite charges for the charge swap rule $\Ucs$. In the latter case, the preference comes from virtual vacancy states and disappears when these states are strongly penalized. The calculations on finite tori support both the mixing at second order between histories at $M=2$ and the dependence of the pair interaction on the vacancy penalty at $M=3$.

The reversible CA provides the microscopic dynamics, while the weak field produces effective interactions familiar from many-body physics. The selection at weak field is related to quantum order-by-disorder, where fluctuations distinguish between classically degenerate configurations~\cite{VillainEtAl1980OrderDisorder,Henley1989OrderingDisorder,Sfairopoulos2025NonlinearCA}. Here, the energy shifts are calculated from virtual defects at one site. For the charge swap rule, the interaction mediated by vacancies is superexchange-like because it is generated by virtual transitions through vacancy states of higher energy~\cite{Anderson1959Superexchange}. Within full occupancy, the preferences for pairs of equal or opposite charge can also be written as local Ising-like couplings.

The results reported here suggest several directions for extending the analysis. One open question is whether different parent Hamiltonians can be grouped according to the effective theory they generate under a weak field. Going beyond second order in the expansion in the weak field may produce couplings between different bricks or tunnelling between distinct histories. It would also be interesting to investigate whether different choices of reversible rule and parent Hamiltonian can be used to generate different local effective interactions. Other reversible rules, parent constructions, and nonuniform perturbations provide natural extensions of the present work.

\section*{Data and code availability}
\addcontentsline{toc}{section}{Data and code availability}
{\sloppy The ancillary files (\texttt{anc/}) contain the Python scripts and numerical dataset (\texttt{qca\_model.py}, \texttt{stiffness.py}, \texttt{history\_counts.py}, \texttt{effective\_matrix.py}, \texttt{finite\_field\_ed.py}, \texttt{charge\_swap\_m3.py}, and \texttt{charge\_swap\_m3\_data.csv}) that execute the RCA rules directly and reproduce the computational results reported in the paper.\par}
\section*{Acknowledgements}
In this work, we used artificial intelligence (AI) tools (free versions of ChatGPT 5, Claude 5, Gemini 3) for Python scripts, literature search, and editorial text editing. All authors reviewed and edited the content as needed and take full responsibility for the content of the publication.

\clearpage
\appendix
\numberwithin{equation}{section}
\section{Exact periodic-history count for the hardcore rule}
\label{app:hardcore-count}

Let $g=\gcd(N,M)$, $R=N/g$, and $m=M/g$. Temporal closure translates each sublattice around cycles of length $R$, leaving $g$ independent cycles on each sublattice. Equation~\eqref{eq:hardcore-ballistic-shifts} therefore implies that a period-$M$ occupation pattern is specified by one even- and one odd-sublattice binary word of length $g$. If these words contain $p_E$ and $p_O$ particles, then the total particle number is
\[
N_{\rm p}=R(p_E+p_O).
\]
At fixed $p_E,p_O$ there are $\binom{g}{p_E}\binom{g}{p_O}$ occupation choices. For $N_{\rm p}>0$, the occupation pattern closes after $M$ full steps and the ordered sequence of $+$ and $-$ species is cyclically rotated by
\[
\kappa\equiv m(p_O-p_E)\pmod {N_{\rm p}}.
\]
A periodic species assignment must then be constant on the $\gcd(N_{\rm p},\kappa)$ cycles of this rotation. Therefore
\begin{equation}
N_0^{\rm hc}(L,M)
=
\sum_{p_E=0}^{g}\sum_{p_O=0}^{g}
\binom{g}{p_E}\binom{g}{p_O}A(p_E,p_O),
\label{eq:hardcore-count}
\end{equation}
with
\begin{equation}
A(p_E,p_O)=
\begin{cases}
1, & p_E+p_O=0,\\[2mm]
2^{\gcd(R(p_E+p_O),\,m(p_O-p_E))}, & p_E+p_O>0.
\end{cases}
\label{eq:hardcore-A}
\end{equation}
Equations~\eqref{eq:hardcore-count}--\eqref{eq:hardcore-A} were verified by direct enumeration on finite rings for $1\le N\le4$ and $1\le M\le6$.

\clearpage
\section{Calculation of the complete stiffness vector for \texorpdfstring{$\Umix$}{U-mix}}
\label{app:stiffness-algorithm}

For $\Umix=U_{56231487}$, each central pair $p_i$ has four neighbors $p_\ell$ obtained by changing one coordinate. For every channel we apply the rule to both pairs and compare the two outputs,
\[
 d_{\rm H}\!\left(\Umix(p_i),\Umix(p_\ell)\right).
\]
Output distance one gives a defect cost $2J$. Output distance two gives a defect cost $3J$ and contributes one to $r_{\Umix}(p_i)$.

\begingroup
\footnotesize
\setlength{\tabcolsep}{2pt}
\renewcommand{\arraystretch}{0.82}
\begin{longtable}{>{\raggedright\arraybackslash}p{0.135\textwidth}
                  >{\raggedright\arraybackslash}p{0.145\textwidth}
                  >{\centering\arraybackslash}p{0.10\textwidth}
                  >{\centering\arraybackslash}p{0.105\textwidth}
                  >{\centering\arraybackslash}p{0.085\textwidth}
                  >{\centering\arraybackslash}p{0.080\textwidth}}
\caption{Calculation of the complete stiffness vector for $\Umix=U_{56231487}$.}\label{tab:umix-complete-stiffness}\\
\toprule
\multicolumn{2}{c}{Input pairs} & \multicolumn{2}{c}{Images under $\Umix$} & & \\
\cmidrule(lr){1-2}\cmidrule(lr){3-4}
Central pair\newline $p_i$ &
Neighbor\newline $p_\ell$ &
$\Umix(p_i)$ &
$\Umix(p_\ell)$ &
Output\newline distance &
$r_{\Umix}(p_i)$ \\
\midrule
\endfirsthead
\multicolumn{6}{c}{\tablename\ \thetable\ (continued)}\\
\toprule
\multicolumn{2}{c}{Input pairs} & \multicolumn{2}{c}{Images under $\Umix$} & & \\
\cmidrule(lr){1-2}\cmidrule(lr){3-4}
Central pair\newline $p_i$ &
Neighbor\newline $p_\ell$ &
$\Umix(p_i)$ &
$\Umix(p_\ell)$ &
Output\newline distance &
$r_{\Umix}(p_i)$ \\
\midrule
\endhead

\multirow[t]{4}{*}{$p_0=(\vac,\vac)$}
& $p_1=(\vac,-)$ & \multirow[t]{4}{*}{$(\vac,\vac)$} & $(+,\vac)$ & 1 & \multirow{4}{*}{2} \\
& $p_2=(-,\vac)$ & & $(+,+)$ & 2 & \\
& $p_4=(\vac,+)$ & & $(-,-)$ & 2 & \\
& $p_5=(+,\vac)$ & & $(\vac,-)$ & 1 & \\
\midrule

\multirow[t]{4}{*}{$p_1=(\vac,-)$}
& $p_0=(\vac,\vac)$ & \multirow[t]{4}{*}{$(+,\vac)$} & $(\vac,\vac)$ & 1 & \multirow{4}{*}{2} \\
& $p_3=(-,-)$ & & $(-,\vac)$ & 1 & \\
& $p_4=(\vac,+)$ & & $(-,-)$ & 2 & \\
& $p_8=(+,-)$ & & $(-,+)$ & 2 & \\
\midrule

\multirow[t]{4}{*}{$p_2=(-,\vac)$}
& $p_0=(\vac,\vac)$ & \multirow[t]{4}{*}{$(+,+)$} & $(\vac,\vac)$ & 2 & \multirow{4}{*}{3} \\
& $p_3=(-,-)$ & & $(-,\vac)$ & 2 & \\
& $p_5=(+,\vac)$ & & $(\vac,-)$ & 2 & \\
& $p_7=(-,+)$ & & $(+,-)$ & 1 & \\
\midrule

\multirow[t]{4}{*}{$p_3=(-,-)$}
& $p_1=(\vac,-)$ & \multirow[t]{4}{*}{$(-,\vac)$} & $(+,\vac)$ & 1 & \multirow{4}{*}{2} \\
& $p_2=(-,\vac)$ & & $(+,+)$ & 2 & \\
& $p_7=(-,+)$ & & $(+,-)$ & 2 & \\
& $p_8=(+,-)$ & & $(-,+)$ & 1 & \\
\midrule

\multirow[t]{4}{*}{$p_4=(\vac,+)$}
& $p_0=(\vac,\vac)$ & \multirow[t]{4}{*}{$(-,-)$} & $(\vac,\vac)$ & 2 & \multirow{4}{*}{3} \\
& $p_1=(\vac,-)$ & & $(+,\vac)$ & 2 & \\
& $p_6=(+,+)$ & & $(\vac,+)$ & 2 & \\
& $p_7=(-,+)$ & & $(+,-)$ & 1 & \\
\midrule

\multirow[t]{4}{*}{$p_5=(+,\vac)$}
& $p_0=(\vac,\vac)$ & \multirow[t]{4}{*}{$(\vac,-)$} & $(\vac,\vac)$ & 1 & \multirow{4}{*}{2} \\
& $p_2=(-,\vac)$ & & $(+,+)$ & 2 & \\
& $p_6=(+,+)$ & & $(\vac,+)$ & 1 & \\
& $p_8=(+,-)$ & & $(-,+)$ & 2 & \\
\midrule

\multirow[t]{4}{*}{$p_6=(+,+)$}
& $p_4=(\vac,+)$ & \multirow[t]{4}{*}{$(\vac,+)$} & $(-,-)$ & 2 & \multirow{4}{*}{2} \\
& $p_5=(+,\vac)$ & & $(\vac,-)$ & 1 & \\
& $p_7=(-,+)$ & & $(+,-)$ & 2 & \\
& $p_8=(+,-)$ & & $(-,+)$ & 1 & \\
\midrule

\multirow[t]{4}{*}{$p_7=(-,+)$}
& $p_2=(-,\vac)$ & \multirow[t]{4}{*}{$(+,-)$} & $(+,+)$ & 1 & \multirow{4}{*}{2} \\
& $p_3=(-,-)$ & & $(-,\vac)$ & 2 & \\
& $p_4=(\vac,+)$ & & $(-,-)$ & 1 & \\
& $p_6=(+,+)$ & & $(\vac,+)$ & 2 & \\
\midrule

\multirow[t]{4}{*}{$p_8=(+,-)$}
& $p_1=(\vac,-)$ & \multirow[t]{4}{*}{$(-,+)$} & $(+,\vac)$ & 2 & \multirow{4}{*}{2} \\
& $p_3=(-,-)$ & & $(-,\vac)$ & 1 & \\
& $p_5=(+,\vac)$ & & $(\vac,-)$ & 2 & \\
& $p_6=(+,+)$ & & $(\vac,+)$ & 1 & \\
\bottomrule
\end{longtable}
\endgroup

Collecting the final column gives
\[
q_{\Umix}=\bigl(r_{\Umix}(p_0),\ldots,r_{\Umix}(p_8)\bigr)
=(2,2,3,2,3,2,2,2,2).
\]
The remaining stiffness vectors in Table~\ref{tab:stiffness-vectors} are obtained by the same calculation. The accompanying \texttt{stiffness.py} file evaluates all nine pairs for the four rules used in the manuscript.

\end{document}